\documentclass[twocolumn]{aastex631}

\usepackage{color}
\usepackage{graphicx}
\usepackage{subfigure}
\usepackage[utf8]{inputenc}
\usepackage{amsmath}
\usepackage{amssymb}
\usepackage{physics}
\usepackage{hyperref}

\newcommand{\diff}{\mathrm{d}}
\newcommand{\vect}[1]{\boldsymbol{#1}}

\begin{document}

\title{Modeling solar energetic neutral atoms in near-Earth space}

% Author data
\correspondingauthor{Edin Husidic}
\email{edin.husidic@utu.fi}

\author[0000-0002-1349-3663]{Edin Husidic}
\affiliation{Department of Physics and Astronomy, University of Turku, 20014 Turku, Finland}

\author[0000-0002-3298-2067]{Rami Vainio}
\affiliation{Department of Physics and Astronomy, University of Turku, 20014 Turku, Finland}

\author[0000-0001-6344-6956]{Nicolas Wijsen}
\affiliation{Department of Mathematics, KU Leuven Kulak, Etienne Sabbelaan 53, 8500 Kortrijk, Belgium }

\author[0000-0001-9325-6758]{Alexandr Afanasiev}
\affiliation{Department of Physics and Astronomy, University of Turku, 20014 Turku, Finland}

\author[0000-0002-0978-8127]{Christina Cohen}
\affiliation{Department of Physics, Math and Astronomy, California Institute of Technology, Pasadena, CA 91125, USA}

\author[0000-0002-7318-6008]{Mihir Desai}
\affiliation{Southwest Research Institute, 6220 Culebra Road, San Antonio, TX 78238, USA}

\author[0000-0003-1093-2066]{George C. Ho}
\affiliation{Department of Physics and Astronomy, University of Texas at San Antonio, San Antonio, TX 78238, USA}

\author[0000-0003-2169-9618]{Glenn M. Mason}
\affiliation{Southwest Research Institute, San Antonio, TX 78238, USA}

\author[0000-0002-9307-4804]{Brent M. Randol}
\affiliation{none, formerly of NASA's Goddard Space Flight Center, Greenbelt, MD 20771}

\begin{abstract}
Major solar energetic particle (SEP) events are believed to produce energetic neutral hydrogen atoms (ENAs) in large numbers, although only two events have been directly identified and more than a dozen candidate events have been indirectly detected via ionospheric proton measurements by the SAMPEX satellite. ENAs provide a direct probe of particle acceleration, because, unlike charged particles, they propagate ballistically from their source free from the blurring effects of interplanetary charged particle transport. After entering Earth's upper atmosphere, however, ENAs become ionized and the produced protons may become trapped at low magnetic latitudes. We present a novel numerical framework that models the propagation and ionization of solar ENAs in the ionosphere and the subsequent transport of the resulting protons using the PARADISE test-particle code. As a first application, we investigate the 2006 December 5 ENA event, which uniquely offers simultaneous ENA data by STEREO and ionospheric proton observations by SAMPEX, enabling direct model validation. Although results depend appreciably on the adopted atmospheric density model and ionization cross sections, the simulations reproduce the timing and morphology of the observed low-altitude near-equatorial proton enhancements, recovering over 60\% of the total observed counts, supporting their interpretation as the products of ionized solar ENAs. This framework provides the first numerical link between solar ENAs and energetic proton measurements in low Earth orbit, enabling future investigations of candidate solar ENA events.
\end{abstract}

\keywords{Solar energetic particles -- Solar-terrestrial interactions  -- Earth ionosphere -- Monte Carlo methods -- Atomic physics}

\received{October 16, 2026}
\revised{December 9, 2026}
\accepted{December 24, 2026}

\section{Introduction}\label{sec:introduction}

Energetic particle populations in the heliosphere, originating from solar, interplanetary, and extrasolar sources, have been extensively documented by in-situ measurements \citep{Reames-2001, Wimmer-Schweingruber-etal-2021}. Of particular interest are solar energetic particles (SEPs), comprising ions and electrons accelerated at solar flare sites and at shock fronts driven by fast coronal mass ejections (CMEs), spanning energies from a few keV/nuc to several GeV/nuc for ions and up to tens of MeV for electrons \citep{Reames-2021}. Due to their potential threat to astronauts and spacecraft, predicting the onset, intensity, and duration of SEP events is a central goal of space weather research. Despite decades of study, the underlying acceleration and transport mechanisms are still incompletely understood \citep{Miteva-etal-2018, Perri-etal-2022, Malandraki-etal-2023}, and early-time characterization of SEP event properties remains an unresolved challenge \citep{Anastasiadis-etal-2019, Papaioannou-et-al-2025}.

A fundamental limitation of in-situ SEP measurements is that processes in the corona and interplanetary space modify the observed particle properties, blurring the relationship between the measured SEP population and its solar source region \citep{Anastasiadis-etal-2019}. Recently, a new window into probing SEP acceleration has opened with the detection of solar energetic neutral hydrogen atoms (ENAs). ENAs are produced in the solar atmosphere via charge exchange processes, where energetic protons accelerated at flare sites and CME-driven shock fronts become neutral \citep{Mewaldt-etal-2009}. Unlike charged particles, ENAs propagate in straight lines without magnetic deflection, scattering, adiabatic cooling, or reacceleration,  and preserve directional information from their source. Furthermore, for observers poorly magnetically connected to the source, ENAs can arrive before the main SEP event, offering a probe of the impulsive acceleration phase that is otherwise difficult to disentangle.

To date, only two solar ENA events have been directly identified, both from measurements of the Solar TErrestrial RElations Observatory (STEREO). The first and best-studied case is the 2006 December 5 event, associated with an X9-class solar flare. Using STEREO-A and STEREO-B measurements, \cite{Mewaldt-etal-2009} identified ENAs arriving directly from the Sun's direction, and the event has since been the subject of several modeling studies focusing on the generation and survival of the ENA flux up to 1~au \citep{Wang-etal-2014, Wang-etal-2022, Randol-etal-2023}. The second case, reported by \citet{Cohen-etal-2024}, is the 2022 February 15 event. Similarly, ENAs were detected following an X-ray solar flare and prior to a large SEP event. The authors identified the particles as solar ENAs based on arrival directions strongly peaked near the solar radial direction, the absence of magnetic field guidance, and a velocity dispersion consistent with ballistic propagation over 1~au.

Prior to the first identification of solar ENAs by \citet{Mewaldt-etal-2009}, \citet{Greenspan-etal-1999} had reported puzzling transient increases of quasi-trapped $\sim$0.8~MeV protons near Earth's magnetic equator in data from the Solar Anomalous and Magnetospheric Particle Explorer (SAMPEX; \citealt{Baker-etal-1993}), operating in a low-altitude polar orbit passing through Earth's ionosphere. These increases occurred several hours after large X-ray flares during geomagnetically quiet periods, and no mechanism could be identified to explain proton access to these locations. \citet{Mason-etal-2021} revisited these events and additional ones, interpreting them as solar ENAs detected via SAMPEX's Low Energy Ion Composition Analyzer (LICA). Direct ENA detection in space is challenging, since ENAs arriving at a spacecraft are registered as protons, ionized either upon hitting the detector or shortly before, and are thus indistinguishable from ambient SEP protons. In Earth's ionosphere, however, the geomagnetic field acts as a filter, excluding SEP protons, while ENAs pass through and become ionized via charge exchange and impact ionization. LICA could thus detect the freshly ionized protons produced from the ENA population, providing an indirect but cleaner signature of solar ENAs. However, no quantitative model currently connects the incident ENA flux to in-situ measurements in low Earth orbit.

Motivated by these findings, we introduce a novel numerical framework to model the propagation and ionization of solar ENAs in Earth's inner magnetosphere and the subsequent transport of the resulting protons in the ionosphere. As a first application, we investigate the 2006 December 5 event, using the ENA time and energy emission profiles from \citet{Mewaldt-etal-2009}. After simulating the ENA propagation and computing their ionization, the resulting protons are transported using the PArticle Radiation Asset Directed at Interplanetary Space Exploration (PARADISE; \citealt{Wijsen-etal-2019}). We compare the simulation results with SAMPEX data and find good agreement, supporting the interpretation of a solar origin for the low-altitude near-equatorial proton populations observed in connection with this event. The model can be used to study additional candidate ENA events, in the context of potential new findings in the SAMPEX data, ongoing missions such as Foresail-1P \citep{Palmroth-etal-2019} and its Particle Telescope (PATE; \citealt{Oleynik-etal-2020}), and future dedicated missions.

The remainder of this paper is structured as follows. In Section~\ref{sec:model}, we describe the numerical model and the individual modeling steps. The results are presented and discussed in Section~\ref{sec:results}, followed by a summary and outlook in Section~\ref{sec:summary}. Additional technical details about the PARADISE code and the modeling steps are deferred to the Appendix, Sections~\ref{app:paradise} to \ref{app:comparison}.

\section{Numerical model}\label{sec:model}

The simulation framework is divided into three parts: i) computation of the background ionosphere with its magnetic field and atmospheric composition (Section~\ref{subsec:ionosphere}); ii) preparation, transport, and ionization of the solar ENAs (Section~\ref{subsec:ionization_ENAs}); and iii) the transport of the resulting energetic protons (Section~\ref{subsec:proton_transport}).

\subsection{Background ionosphere}\label{subsec:ionosphere}

\begin{figure}[t]
    \centering
    \includegraphics[width=1.0\linewidth]{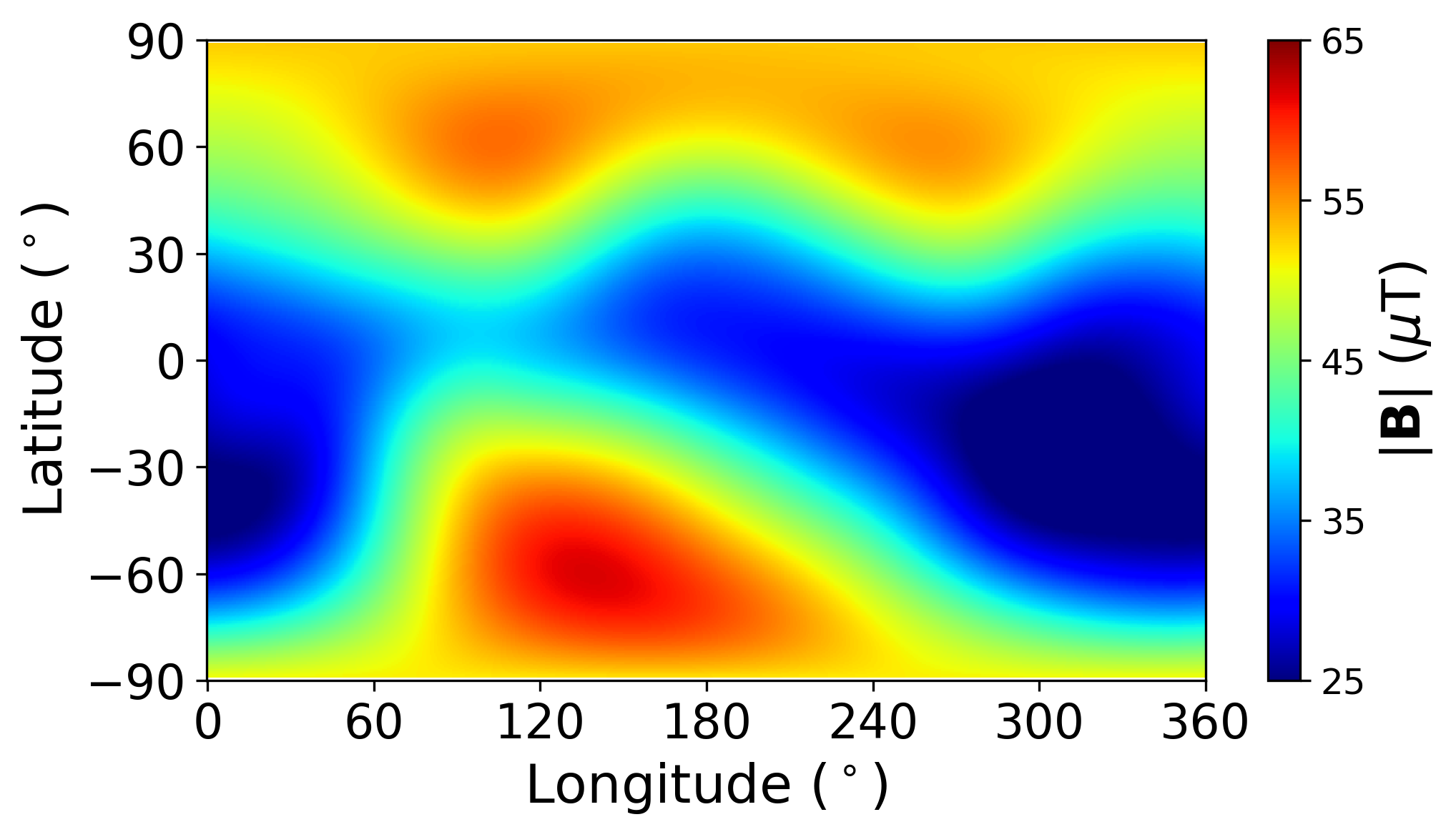}
    \caption{Magnetic field strength at an altitude of $\sim$150~km for the IGRF configuration, showing typical values between 25~$\mu$T and 65~$\mu$T. The SAA, spanning approximately latitudes $-50^\circ$ to $0^\circ$ and longitudes $-90^\circ$ to $+40^\circ$, is clearly visible.}
    \label{fig:bfield_igrf}
\end{figure}

The simulation domain encompasses the ionosphere and inner magnetosphere, described by a spherical shell with inner radius $R_\mathrm{in} = R_\mathrm{E} + 100$~km and outer radius $R_\mathrm{out} = R_\mathrm{E} + 2000$~km ($R_\mathrm{E}$ being Earth's radius). The proton transport code requires the magnetic field and plasma bulk velocity. The magnetic field is computed using the International Geomagnetic Reference Field (IGRF), which provides a spherical-harmonic model of Earth's internal magnetic field and is updated every five years \citep{Alken-etal-2021}. Figure~\ref{fig:bfield_igrf} shows a map of the magnetic field computed by the code at low altitude, illustrating departures from an idealized dipole configuration, including the South-Atlantic Anomaly (SAA; \citealt{PavonCarrasco-DeSantis-2016}). Since ionospheric plasma flow speeds are typically below 1~km~s$^{-1}$ (e.g., \citealt{Kelly-2009}), we set $\vect{U}_\mathrm{bulk} = \vect{0}$ throughout the simulation domain.

The ionization of ENAs involves charge exchange and impact ionization, both of which require the particle number densities of various neutral and ion species. Neutral number densities (He, O, N$_2$, O$_2$, N) are obtained from the empirical global reference atmospheric model NRLMSISE-00 \citep{Picone-etal-2002}. NRLMSISE-00 is driven by the 81-day F10.7A and previous-day F10.7 solar flux indices together with the three-hourly Ap geomagnetic index. For the simulation in this paper, we use F10.7 $=$ 102.4, F10.7A $=$ 91.3, and Ap $=$ 3, obtained from the CelesTrak database\footnote{\url{https://celestrak.org/SpaceData/}}.

The number densities for electrons and ions (O$^+$, H$^+$, He$^+$) are taken from the International Reference Ionosphere (IRI) model \citep{Bilitza-etal-2022}. The IRI model provides monthly mean electron density data, while individual ion species densities are reconstructed from the corresponding relative abundances. Since the IGRF is defined at a fixed epoch and the background atmosphere is specified by averaged solar and geomagnetic indices, we construct a static snapshot of the background ionosphere in the corotating frame.

\subsection{Propagation and ionization of ENAs}\label{subsec:ionization_ENAs}

Solar ENAs are believed to be produced in the lower solar atmosphere via charge exchange. Once produced, they are subject to re-ionization in the corona, but most ENAs remain neutral on their 1~au journey to Earth \citep{Mewaldt-etal-2009}. We model the ENA flux as a uniform beam of radius $R_\mathrm{out}$ incident on Earth, discretized into $N_\mathrm{LOS} = 10^4$ straight lines of sight (LOS) along which the ENAs propagate. The LOS starting points are distributed uniformly over the Sun-facing hemisphere at $R_\mathrm{out}$, and each LOS is discretized into nodes with a spacing of 5~km between $R_\mathrm{out}$ and $R_\mathrm{in}$. Details about the geometrical construction are presented in Appendix~\ref{app:probabilities}. 

The ENA energy spectrum follows a power law \citep{Mewaldt-etal-2009},
\begin{align}
\frac{dF}{dE} = K \left(\frac{E}{1\,\mathrm{MeV}}\right)^{-\alpha}\,, \label{eq:dFdE}
\end{align}
with spectral index $\alpha = 2.46$ and normalization $K \approx 56$~cm$^{-2}$~MeV$^{-1}$, obtained by fitting the observed fluence spectrum presented in \citet{Mewaldt-etal-2009}. We define logarithmically spaced energy bins between $E_\mathrm{min} = 700$~keV and $E_\mathrm{max} = 5$~MeV, and compute the fluence $F_k$ in each energy bin analytically from Eq.~\eqref{eq:dFdE}. Although \citet{Mewaldt-etal-2009} determined the spectral index from observations above 1.6~MeV, we extend the energy range down to 700~keV, assuming the same power law holds, to account for the lower energy threshold of SAMPEX.

\begin{figure*}[t]
    \centering
    \includegraphics[width=1.0\linewidth]{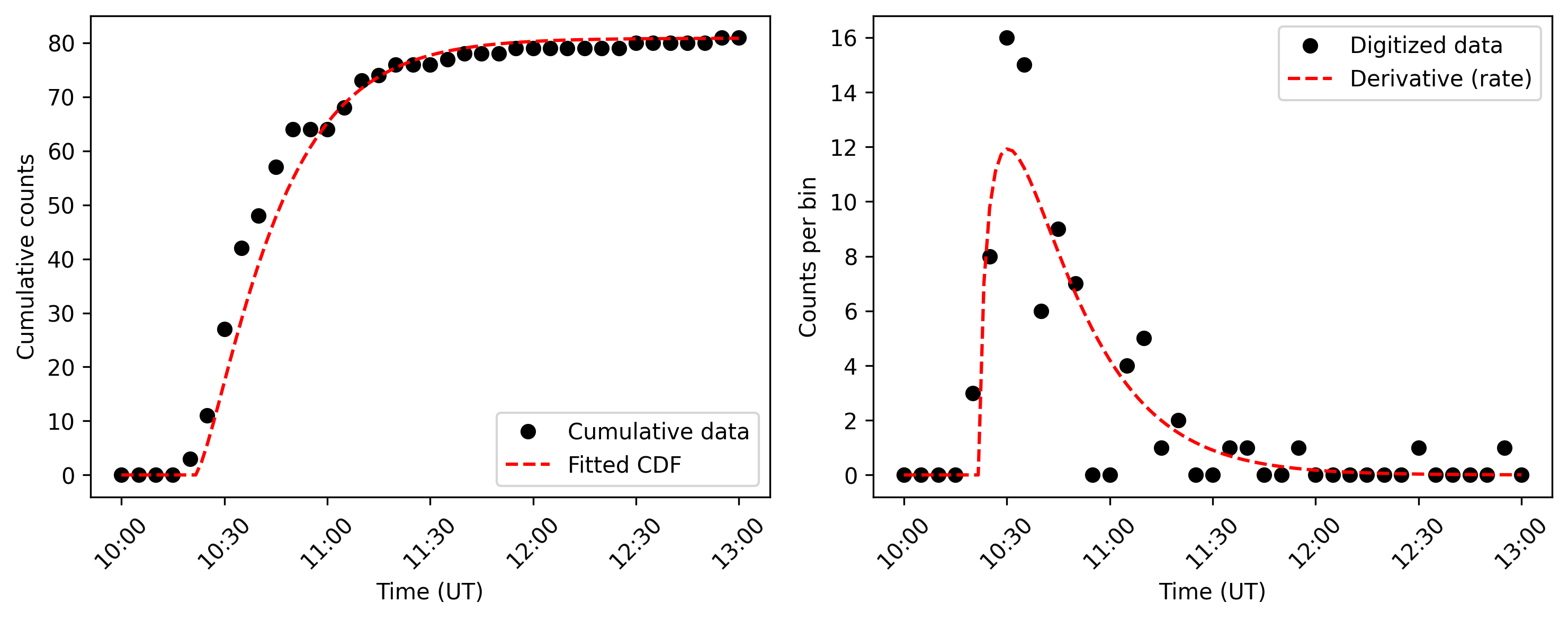}
    \caption{Emission time profile for the 2006 December 5 event. Left: cumulative ENA counts (black dots) from the emission profile in \citealt{Mewaldt-etal-2009}, with the fitted cumulative distribution function (CDF; red dashed line). Right: corresponding digitized ENA counts and the derivative of the fitted CDF (red dashed line), giving the count rate per 5~minute bin used to construct the time weight distribution $w_i$.}
    \label{fig:time_profile}
\end{figure*}

For the time distribution, we digitize the ENA count profile shown in Fig.~3 of \citet{Mewaldt-etal-2009} and compute the cumulative count profile $Q(t)$. We fit $Q(t)$ with a scaled regularized incomplete cumulative distribution function (CDF),
\begin{align}
    Q(t) = N_0 \, P\,\left(\ell + 1,\, \frac{t - t_0}{\theta}\right)\,,
    \label{eq:C(t)}
\end{align}
where $P$ denotes the regularized lower incomplete gamma function, $N_0$ is fixed to the total observed count, and $t_0$, $\theta$, and $\ell$ are free parameters determined numerically by least-squares fitting to the cumulative count profile (left panel of Fig.~\ref{fig:time_profile}). Differentiating analytically yields the emission rate profile,
\begin{align}
    \frac{\mathrm{d}Q(t)}{\mathrm{d}t} = \frac{N_0}{\theta} \frac{x^\ell\, e^{-x}}{\Gamma(\ell + 1)}\,, \quad x = \frac{t - t_0}{\theta}\,, \label{eq:dCdt}
\end{align}
which is evaluated on a fine time grid and normalized as $w_i = (\mathrm{d}Q/\mathrm{d}t)_i \,/\, \sum_i (\mathrm{d}Q/\mathrm{d}t)_i$, to obtain time weights summing to unity (right panel of Fig.~\ref{fig:time_profile}). The arrival time $t_{i,k}^\mathrm{arr}$ at Earth of ENAs emitted at time $t_i^\mathrm{emit}$ with energy $E_k$ is
\begin{align}
t_{i,k}^\mathrm{arr} = t_i^\mathrm{emit} + \frac{1\,\mathrm{au}}{v_k^\mathrm{ENA}}\,,
\end{align}
where the second term is the ballistic time of flight using the speed $v_k^\mathrm{ENA}$ corresponding to the particular energy bin $k$. This velocity dispersion sets the timing of the ENA ionization events and the resulting proton injection into PARADISE, and determines the simulation time window. The time-resolved fluence per energy bin is then $\Phi_{i,k} = w_i \, F_k$.

Because the total number of ENAs intercepted by Earth is $\sim$$10^{20}$ (see Appendix~\ref{app:probabilities}), we use a Monte Carlo (MC) approach to downsample the particle population. For each LOS, we assign $N_\mathrm{MC} = 10^4$ MC particles distributed across the time-energy bins proportionally to $\Phi_{i,k}$, with each MC particle carrying a statistical weight equal to the number of physical ENAs it represents.

Along each LOS, ionization is modeled via charge exchange with O$^+$, and impact ionization from electrons, protons, and several neutral species (see Appendix~\ref{app:cross-sections} for details). Photoionization as well as processes such as charge exchange with neutral H or He$^+$ are negligible over the considered timescales and thus excluded (see Appendices~\ref{app:probabilities} and \ref{app:cross-sections}). The survival probability of an ENA from the entry node $s_0$ up to node $s_k$ along the LOS is given by
\begin{align}
P_\mathrm{surv}(s_k) = \exp\left(-\int_{s_0}^{s_k} \frac{\nu_\mathrm{tot}}{v_\mathrm{ENA}}\,ds\right)\,, \label{eq:P_surv}
\end{align}
where $\nu_\mathrm{tot} = \sum_j \sigma_j\,v_\mathrm{ENA}\,n_j$ is the total ionization rate summed over all processes $j$, with $\sigma_j$ and $n_j$ the cross section and number density of the $j$-th background species, and $v_\mathrm{ENA}$ the ENA speed. The ionization location and time, along with the MC particle's momentum, pitch angle, and statistical weight, are stored and passed as injection samples to PARADISE. Further details about the survival probability computations are deferred to Appendix~\ref{app:probabilities}.

\subsection{Proton transport}\label{subsec:proton_transport}

After computing the ionization events from the incoming ENA flux, we run the PARADISE simulation using the single background snapshot, which is rotated based on the elapsed time and Earth's rotation rate. We run the PARADISE simulation for approximately 4~hours covering 2006 December 5, 1100UT to 1500UT. This window allows the bulk of the particles emitted during the main ENA pulse between $\sim$1020UT and $\sim$1100UT to arrive, encompasses the main observed enhancements, and is sufficient to demonstrate the key features of the event.

\begin{figure*}
    \centering 
    \includegraphics[width=\linewidth]{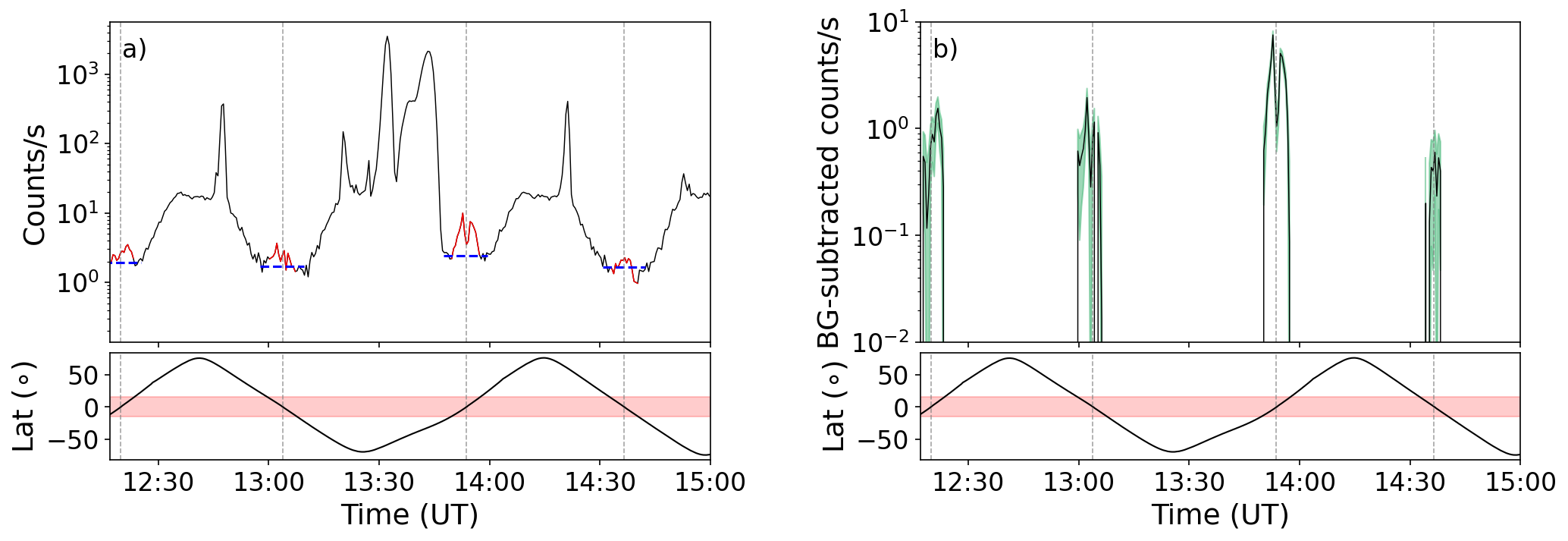}
    \caption{Count rates (top panels) measured by SAMPEX during its orbit on 2006 December 5 and the corresponding magnetic latitude of the satellite (bottom panel). Panel a) shows the full count rates with the background levels indicated as blue dashed lines. Panel b) shows the background-subtracted count rates within the magnetic latitude range of $\pm 15^\circ$, with the 1$\sigma$ uncertainties shown as light-green shaded regions. This interval is highlighted in red in panel a) and indicated by the light-red shaded region in the lower panels. The data are shown as 30-second averages of the original one-second measurements, matching the sampling cadence of the PARADISE output. The vertical gray dashed lines in all panels mark the four equatorial crossings, which occur at alternating magnetic local times (MLT) of $\approx$13.67, 1.85, 13.69, and 1.58~hr, respectively.}
    \label{fig:sampex}
\end{figure*}

PARADISE was originally designed for transport simulations of SEPs in the inner heliosphere and corona \citep{Wijsen-etal-2019, Husidic-etal-2024}, where the particles are transported by numerically integrating the focused transport equation (FTE) in a stochastic manner, including transport coefficients describing scattering in pitch angle and momentum space as well as spatial perpendicular diffusion. For the present simulation, we set all three diffusion coefficients to 0, but include the guiding-center drift velocity that encompasses the main drift types except gravitational drifts, which are negligible (see Appendix~\ref{app:paradise} for details). The FTE thus reduces to a deterministic description of guiding-center transport in which the particle pitch angle evolves through magnetic focusing, consistent with conservation of the magnetic moment (i.e., first adiabatic invariant).

With momentum diffusion, pitch-angle diffusion, and plasma bulk motion neglected, the simulated protons do not undergo energy losses or pitch-angle scattering. In reality, protons do undergo energy losses from atmospheric Coulomb collisions \citep{Walt-MacDonald-1964, Farley-Walt-1971, Li-etal-2020}, which can also alter the pitch angle \citep{Schulz-Lanzerotti-1974}. However, for the simulation timescale of hours we assume both effects to be negligible, justified by the comparatively long collisional loss times reported, for instance, by \citet{Walt-MacDonald-1964} and \citet{Farley-Walt-1971}.

The PARADISE code outputs three-dimensional spatio-temporal differential intensities $J$. Using the geometrical factor of $G = 0.6$~cm$^2$~sr of the LICA instrument \citep{Mason-etal-2021}, we follow the orbit of the SAMPEX satellite and calculate the count rates $C$ as
\begin{align}
    C = \sum_k G\,J_k\,\Delta E_k\,, \label{eq:counts}
\end{align}
where $\Delta E_k$ is the $k$-th energy bin in units of MeV, and $J_k$ is the differential intensity in energy bin $k$ in units of (MeV~s~sr~cm$^2$)$^{-1}$.

\section{Results and Discussion}\label{sec:results}
\subsection{SAMPEX observations}

Figure~\ref{fig:sampex} shows count rates measured by SAMPEX on its low-altitude polar orbit at typical altitudes of 520--670~km during the 2006 December 5 event. The left panel presents the full count rates together with the satellite's magnetic latitude. The shaded region in the lower panels indicates the interval within $\pm 15^\circ$ magnetic latitude, with the corresponding count rates highlighted in red and the background levels indicated as blue dashed lines. Outside this region, the count rate is dominated by trapped-particle populations encountered along the orbit, including enhancements associated with the radiation belts and the SAA \citep{Mason-etal-2021}. To evaluate the sensitivity of the choice of the underlying magnetic field, we included a comparison to an idealized dipole field in Appendix \ref{app:comparison}. The four equatorial crossings in this interval occur at alternating magnetic local times (MLT) given in the caption of Fig.~\ref{fig:sampex} and indicated by vertical gray dashed lines in all panels.

Within the equatorial latitude range, distinct enhancements above the background are visible. The background arises from two sources. High-energy cosmic rays can reach low-magnetic latitudes and interact in the spacecraft material, producing secondary particles such as neutron decay products, electrons, and scattered protons, which can trigger the detector. In addition, leakage currents in the solid state detectors occasionally cause spurious counts.

To estimate the background level, we compute the mean count rate using two-minute windows immediately before and after each equatorial pass. This window is long enough to give a stable mean (four 30-second bins on each side) while avoiding contamination from radiation belt and non-ENA populations at higher latitudes. Testing longer time windows showed contamination from non-ENA populations increasing the mean background level, while shorter windows risk being too noisy. We further examined equatorial passes of SAMPEX between midnight and 1100UT of the event day, well before the arrival of the first solar ENAs. These passes show in the low-latitudinal regions mean count rates of $\sim$1.6--2.1~counts/s. These are consistent with the background estimates of $\sim$1.7--2.4~counts/s derived from the two-minute windows during the event passes. We note that using longer or shorter time windows for the background level estimation would result in larger or smaller background subtractions, ultimately affecting the comparison between the SAMPEX data and our model.

To isolate the signal, the right panel shows the count rates after background subtraction, retaining only measurements within the equatorial latitude range. The light-green shaded bands around the background-subtracted count rates indicate the 1$\sigma$ uncertainty determined using Poisson statistics. The peak count rates range from a few counts per second to about eight counts per second, with the largest enhancement occurring between 1345UT and 1400UT. Time-integrating all counts in the highlighted $\pm 15^\circ$ magnetic latitude range yields $\sim$1873 counts in the displayed time window.

The four equatorial passes of SAMPEX show significant variation in the number of total counts. The first two passes, occurring around 1217--1223UT and 1300--1308UT, yield $\sim$261 and $\sim$287 counts, respectively. The third pass, between 1350--1357UT, is the most intense with $\sim$1237 counts, which accounts for approximately two thirds of the total count. The fourth pass, between 1433--1440UT, has only $\sim$88 counts.

The equatorial enhancements exhibit a structured, partially double-peaked profile. As discussed by \citet{Mason-etal-2021}, this feature is an instrumental effect caused by a $\sim$$180^\circ$ spacecraft roll performed near the magnetic equator to avoid pointing the detector into the ram direction. The observed spin modulation of the count rate rules out very high-energy protons, which would penetrate the thin telescope walls regardless of pointing direction, leaving low-energy protons near the instrument threshold as the most likely explanation \citep{Mason-etal-2021}.

The enhancements in the equatorial latitude range were identified by \citet{Mason-etal-2021} as signatures of solar ENAs based on their transient appearance during geomagnetically quiet conditions a few hours after large X-ray solar flares, with arrival times consistent with ENA flight times. This interpretation is further supported by the geomagnetic cutoff rigidity. A particle's magnetic rigidity, $R = p\,c/q$, where $p$ is its momentum magnitude, $q$ its charge, and $c$ the speed of light, determines how readily it can penetrate Earth's magnetic field. At the magnetic equator, the cutoff rigidity exceeds 10~GV \citep{Pomerantz-1971}, whereas a proton with an energy of 0.7--5~MeV has a rigidity roughly two orders of magnitude smaller. Consequently, ordinary SEPs of these energies cannot access the equatorial region directly from interplanetary space. Solar ENAs, however, are unaffected by the geomagnetic field and can penetrate into the upper atmosphere, where some become ionized. Depending on their pitch angle, the resulting protons can become temporarily trapped on geomagnetic field lines and mirror near the magnetic equator. We note that during quiet magnetospheric conditions terrestrial ENAs have also been detected near the equator (e.g., \citealt{Wang-etal-2010}). However, these are observed in the 5--90~keV range, well below the $> 600$~keV detection threshold of SAMPEX. Therefore, they cannot contribute to the count rates observed by SAMPEX.

\subsection{Simulation results and comparison}\label{subsec:simulation_results}
\begin{figure}[t]
    \centering
    \includegraphics[width=1.0\linewidth]{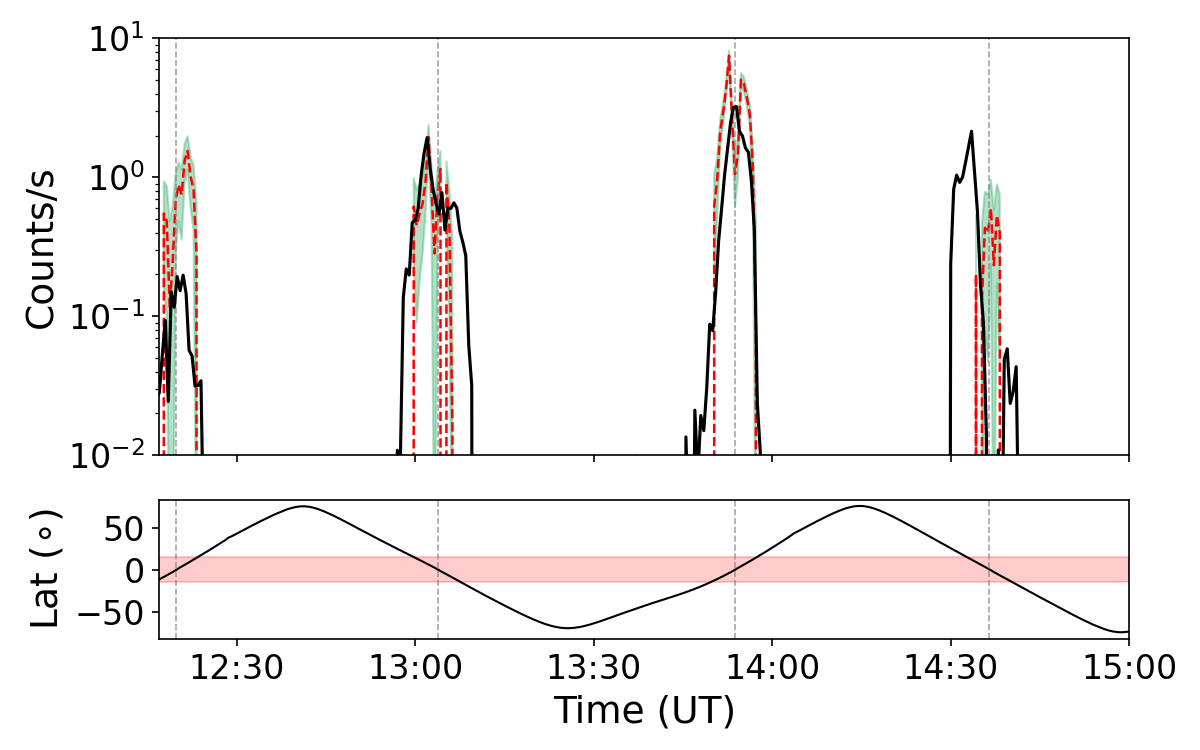}
    \caption{Comparison of PARADISE simulation results with SAMPEX observations. The panel layout follows Fig.~\ref{fig:sampex}. PARADISE results using the IGRF are shown as solid black lines, SAMPEX count rates from Fig.~\ref{fig:sampex} as red dashed lines, and the SAMPEX 1$\sigma$ uncertainties as light-green shaded regions. The vertical gray dashed lines mark the equatorial crossings with the MLT given in the caption of Fig.~\ref{fig:sampex}.}
    \label{fig:paradise_counts}
\end{figure}

Figure~\ref{fig:paradise_counts} shows count rates obtained from the PARADISE simulation, using the same layout of the panels as Fig.~\ref{fig:sampex}. Since PARADISE models only the transport of protons originating from ionized solar ENAs, it does not include the radiation belt and SAA contributions visible in the SAMPEX observations. Consequently, only the equatorial ENA-related signal is present. Additionally, the corresponding SAMPEX counts with their 1$\sigma$ uncertainty bands from the right subfigure of Fig.~\ref{fig:sampex} are included.

The simulation results clearly show the ENA signatures at near-equatorial latitudes, qualitatively coinciding with the peaks in the SAMPEX data. The fourth equatorial pass exhibits a double-peaked structure in the simulation, where the left peak extends beyond the $\pm 15^\circ$ window, but both peaks together bracket and overlap with the SAMPEX observation. After the ENAs became ionized, those with favorable pitch angles became trapped by the geomagnetic field and were encountered by the virtual spacecraft following SAMPEX's original orbit. Count rates are computed using the maximum directional intensity over pitch angle rather than an omnidirectional intensity. This choice is motivated by the observing geometry of SAMPEX/LICA. The instrument boresight was kept pointed perpendicular to the magnetic field near the magnetic equator in order to observe the trapped particle populations at 90$^\circ$ pitch angle, where the directional intensity peaks (see Fig.~2d in \citealt{Mason-etal-2021}). With this approach, the total number of counts in the displayed time window is about 1240, corresponding to about 66\% of the SAMPEX counts (compared to approximately 33\% or about 614 total counts when using the omnidirectional intensity). For the most intense third pass, the simulated peak count rates remain roughly a factor of 1.5 to 2 below the highest SAMPEX observations. We note that different time windows for the background subtraction affects these ratios of simulated counts to SAMPEX counts. Testing time windows from 0.5 to 5~minutes, the model-to-SAMPEX count ratio ranges from $\sim$58\% for the shortest time windows, which are too noisy, to $\sim$93\% for the longest windows, which are contaminated by non-ENA particle populations and not reliable. The choice of background time window therefore contributes to the uncertainty in the comparison between our model to the SAMPEX observations.

Similarly to the SAMPEX count rates, our simulated count rates also vary considerably across the four equatorial passes. The corresponding simulated counts are $\sim$38, $\sim$384, $\sim$641, and $\sim$177. The first pass is strongly underestimated in the simulation ($\sim$15\% of SAMPEX). This is likely related to a timing offset in the fitted ENA input spectrum shown in Fig.~\ref{fig:time_profile}, which causes the simulated ENA pulse to arrive slightly later than observed. For the remaining passes, our model overestimates the second pass by a factor of $\sim$1.3 and the fourth pass by a factor of $\sim$2.0, and underestimates the third pass by a factor of $\sim$0.5. These discrepancies between the individual passes may reflect, beside timing sensitivities, accumulated trajectory errors discussed below.

We note that the approach of using the maximum directional intensity represents an upper bound, corresponding to a detector that always views the peak of the pitch angle distribution. In practice, SAMPEX/LICA may not have sampled this maximum at every instant, for example during spacecraft roll maneuvers, placing the true contribution somewhere between the omnidirectional ($\sim$33\%) and maximum directional ($\sim$66\%) estimates.

Several factors may explain why the PARADISE count rates fall below those of the SAMPEX observations. One source of uncertainty is the background atmosphere used to compute the ENA ionization. The NRLMSISE-00 and IRI models represent average atmospheric and ionospheric conditions parameterized by solar and geomagnetic indices rather than the instantaneous state during the event \citep{Picone-etal-2002,Bilitza-etal-2022}, while the ionization probability scales directly with the local target density. In particular, strong X-class flares produce intense EUV and X-ray bursts that can rapidly heat and expand the thermosphere and enhance ionospheric densities above what these empirical models can capture \citep{Pawlowski-etal-2008, Le-etal-2012}. Consequently, variations in the actual atmospheric and ionospheric densities during the event can lead to different production rates. As a sensitivity test, increasing the background density by a factor of ten resulted in noticeably larger count rates (not shown), demonstrating that the simulated proton intensities are controlled by the assumed density distribution. The potential effect of enhanced solar activity on the survival probabilities and the background neutral density is illustrated in Appendices~\ref{app:probabilities} and \ref{app:cross-sections}, respectively.

Additionally, uncertainty arises from some of the ionization cross sections utilized in the ENA transport model. While several interaction channels are described using published measurements and parameterizations, cross-section data are not available for all relevant target species over the considered energy range. In those cases, empirical scaling relations and fitted parameterizations were employed (see Appendix~\ref{app:cross-sections} for details), whose uncertainties directly propagate into the predicted proton production rates and consequently the simulated count rates.

A third source of uncertainty lies in the numerical integration of the guiding-center equations. Particle trajectories in PARADISE are advanced using the Euler–Maruyama scheme intended for stochastic differential equations (SDEs). Since all diffusion coefficients are set to zero, the integration reduces to a first-order explicit Euler scheme, in which the guiding-center velocity is evaluated from the local magnetic field at the beginning of each timestep. The particle is then advanced over the full timestep using this velocity, effectively assuming that the computed guiding-center velocity remains valid throughout the step. In the strongly non-uniform geomagnetic field, the field direction and gradients can change noticeably over a single timestep, leading to accumulated integration errors in the particle trajectories. Such errors may produce artificial cross-field transport and premature loss of otherwise trapped particles, thereby reducing the simulated count rates. Timestep sensitivity tests showed that increasing the timestep led to a systematic outward drift of individual particle trajectories and increased loss of trapped particles. In the present simulations, the smallest computationally feasible timestep was adopted to minimize these integration errors.

The choice of magnetic field model introduces additional uncertainty, as demonstrated by the comparison with an idealized dipole field in Appendix~\ref{app:comparison}. The dipole simulation yields total counts of approximately 52\% of the SAMPEX observations, compared to about 66\% for IGRF. However, the differences in the dipole field topology from the real geomagnetic field cause some simulated trapped particle peaks to appear at locations outside the $\pm 15^\circ$ magnetic latitude window, which leads to larger discrepancies across the equatorial passes compared to the IGRF case. This supports the use of the IGRF as the more appropriate model. The IGRF is the standard model for Earth's internal field and is expected to be the dominant contribution at the low altitudes where most ionization occurs. External magnetospheric current systems captured by models such as the Tsyganenko model \citep{Tsyganenko-Sitnov-2005} are negligible at these altitudes and are therefore not expected to significantly affect the results.

In contrast to the above, the assumed ENA energy spectrum could act in the opposite direction, partially compensating the underestimate. The spectral index taken from \citet{Mewaldt-etal-2009} was inferred from observations above 1.6~MeV, whereas our model extrapolates the same power law down to 700~keV to match the SAMPEX energy threshold. 
If the actual spectrum were flatter below 1.6~MeV as modeled by \cite{Randol-etal-2023}, the incident ENA population at lower energies would be smaller than assumed here, potentially yielding fewer ionization events and consequently lower modeled proton count rates.

The relative contributions of these uncertainty sources have not been individually quantified. Improvements to the numerical integration scheme are expected to primarily affect the later orbital passes, when accumulated trajectory errors cause early loss of otherwise trapped particles. The atmospheric density and cross-section uncertainties, by contrast, affect the proton production rates and would therefore scale the overall count rates more uniformly across all passes. The spectral uncertainty would similarly affect the overall normalization of the injected ENA flux, scaling the count rates across all passes, but acting in the opposite direction.

Despite underestimating the absolute count rates, the simulation reproduces the principal observational characteristics of the event, namely the appearance of transient proton enhancements near the magnetic equator at the expected arrival times following the solar ENA pulse. This supports the interpretation that the observed SAMPEX signatures originate from ENAs that become ionized in the upper atmosphere and subsequently undergo trapped guiding-center motion.

\section{Summary and outlook}\label{sec:summary}

We presented a novel numerical framework for simulating the propagation and ionization of solar ENAs in Earth's ionosphere and the subsequent transport of the resulting protons using the PARADISE test-particle code. The framework incorporates the IGRF magnetic field, empirical neutral and ionospheric density models, and cross-section-based ionization probabilities computed along straight LOS. As a first application and validation test, we studied the 2006 December 5 event, which uniquely combines direct ENA measurements by STEREO with indirect ionospheric proton observations by SAMPEX. Good agreement between the simulated and observed near-equatorial proton enhancements supports their interpretation as ionization products of solar ENAs, constituting the first self-consistent numerical framework linking solar ENA observations and energetic proton measurements in low Earth orbit.

Despite this agreement, the simulated peak count rates remain for most equatorial passes below the SAMPEX observations, with the total simulated counts amounting to about two thirds of those observed. As discussed, this ratio depends noticeably on the choice of background subtraction window. Potential sources of this discrepancy include the use of averaged rather than event-specific atmospheric and ionospheric density models, empirical approximations for some ionization cross sections, and accumulated integration errors from the first-order Euler scheme used to advance particle trajectories. 
The atmospheric density, cross section, and integration uncertainties all tend to underestimate the simulated count rates, while the spectral uncertainty works in the opposite direction.

In summary, our results demonstrate that solar ENAs can generate observable trapped proton populations in Earth’s magnetosphere, providing a physically consistent explanation for the transient proton enhancements observed by SAMPEX.

Future improvements could address these uncertainties on several fronts. Replacing the averaged background models with event-specific atmospheric and ionospheric density profiles would improve the accuracy of the ENA ionization rates. Adopting a higher-order or predictor-corrector integration scheme, together with systematic convergence tests, would reduce trajectory integration errors. Improving or extending the ionization cross-section database would further reduce uncertainties in the proton production rates. 
Beyond model improvements, the framework can be applied to the growing number of candidate events identified by \citet{Mason-etal-2021}. Furthermore, future observations from low Earth orbit (LEO) instruments with spectral resolution capabilities, such as the PATE instrument on Foresail-1P \citep{Oleynik-etal-2020}, will provide richer datasets enabling more detailed simulation studies and a deeper understanding of solar ENA transport and ionization in Earth's ionosphere.

\section*{Acknowledgments}

This work made use of data from the SAMPEX mission, obtained through the SAMPEX Data Center at the California Institute of Technology. The computational resources and services used in this work were provided by the VSC (Flemish Supercomputer Center), funded by the Research Foundation Flanders (FWO) and the Flemish Government---department WEWIS. The authors wish further to acknowledge CSC – IT Center for Science, Finland, for computational resources. 
The University of Turku team acknowledges support by the Research
Council of Finland (ENERGISE, grant No. 364853; SpaceResilience, grant
No. 374097).
N.~W.~acknowledges funding from projects G024226N (FWO) and 3E241013 (KU Leuven starting grant).  

\appendix

\section{PARADISE}\label{app:paradise}

PARADISE solves the FTE to obtain spatio-temporal particle intensity distributions. The distribution function $f = f(\vect{x}, p, \mu, t)$ is assumed to be gyrotropic and depends on spatial coordinates $\vect{x}$, momentum magnitude $p$, time $t$, and pitch angle cosine $\mu = \cos \alpha$ with $\alpha = \arctan(v_\perp / v_\parallel)$, where $v_\perp$ and $v_\parallel$ are the velocity components perpendicular and parallel to the ambient magnetic field. The full FTE implemented in PARADISE is
\begin{align}
    \frac{\partial f}{\partial t} 
    + \frac{\diff\vect{x}}{\diff t} \cdot \nabla f 
    + \frac{\diff \mu}{\diff t} 
    \frac{\partial f}{\partial \mu} 
    + \frac{\diff p}{\diff t} 
    \frac{\partial f}{\partial p}
    = \frac{\partial}{\partial \mu} 
    \left(D_{\mu\mu} \frac{\partial f}{\partial \mu} \right)
    + \nabla \cdot \left( \vect{\kappa}_\perp
    \cdot \nabla f \right) \label{eq:fte}\,,
\end{align}
where the right-hand side contains the pitch angle diffusion coefficient $D_{\mu\mu}$ and the spatial cross-field diffusion tensor $\boldsymbol{\kappa}_\perp$, relevant in the corona and inner heliosphere where magnetic turbulence drives pitch-angle scattering and perpendicular transport. In the present application, these diffusion terms are set to zero, and setting $\vect{U}_\mathrm{bulk} = \vect{0}$ 
eliminates the $\mathrm{d}p/\mathrm{d}t$ term, reducing Eq.~\eqref{eq:fte} to 
\begin{align}
    \frac{\partial f}{\partial t} 
    + \frac{\diff\vect{x}}{\diff t} \cdot \nabla f 
    + \frac{\diff \mu}{\diff t} 
    \frac{\partial f}{\partial \mu} 
    = 0 \label{eq:fte_simplified}\,.
\end{align}

The remaining advection terms are governed by
\begin{align}
    \frac{\diff \vect{x}}{\diff t} 
    &= \vect{U}_\mathrm{d} + 
    \mu\,v\,\vect{b} \label{eq:dxdt}\,, \\
    \frac{\diff \mu}{\diff t} 
    &= \frac{1 - \mu^2}{2} v\,\nabla \cdot \vect{b}\,,
    \label{eq:dmudt}
\end{align}
where $\vect{b}$ is the magnetic field unit vector and $\vect{U}_\mathrm{d}$ is the guiding-center drift velocity. To first order in the gyroradius, it retains the gradient- and curvature-drift contributions\footnote{The full expression also includes terms associated with time-varying fields and the polarization drift, which are higher-order and neglected here \citep{Wijsen-2020}.},
\begin{align}
    \vect{U}_\mathrm{d} = \frac{v\,p}{q\,B} \left[\frac{1 - \mu^2}{2\,B}\vect{b} \times \nabla B + \mu^2 (\nabla \times \vect{b})_\perp \right]
    \label{eq:drift_velocity}
\end{align}
with $(\nabla\times\vect{b})_\perp := \nabla\times\vect{b} 
- (\vect{b}\cdot\nabla\times\vect{b})\,\vect{b}$ \citep{Wijsen-2020}.

PARADISE solves Eq.~\eqref{eq:fte} by reformulating it as an equivalent set of stochastic differential equations (SDEs), which are integrated to evolve the position, momentum, and pitch-angle cosine of so-called pseudo-particles representing phase-space density elements \citep{Strauss-Effenberger-2017}. In the present application, with all diffusion terms removed, the SDE system reduces to a set of ordinary differential equations, integrated using a first-order explicit Euler scheme.

\section{ENA propagation and ionization}\label{app:probabilities}

\begin{figure}[t]
    \centering
    \includegraphics[width=0.9\linewidth]{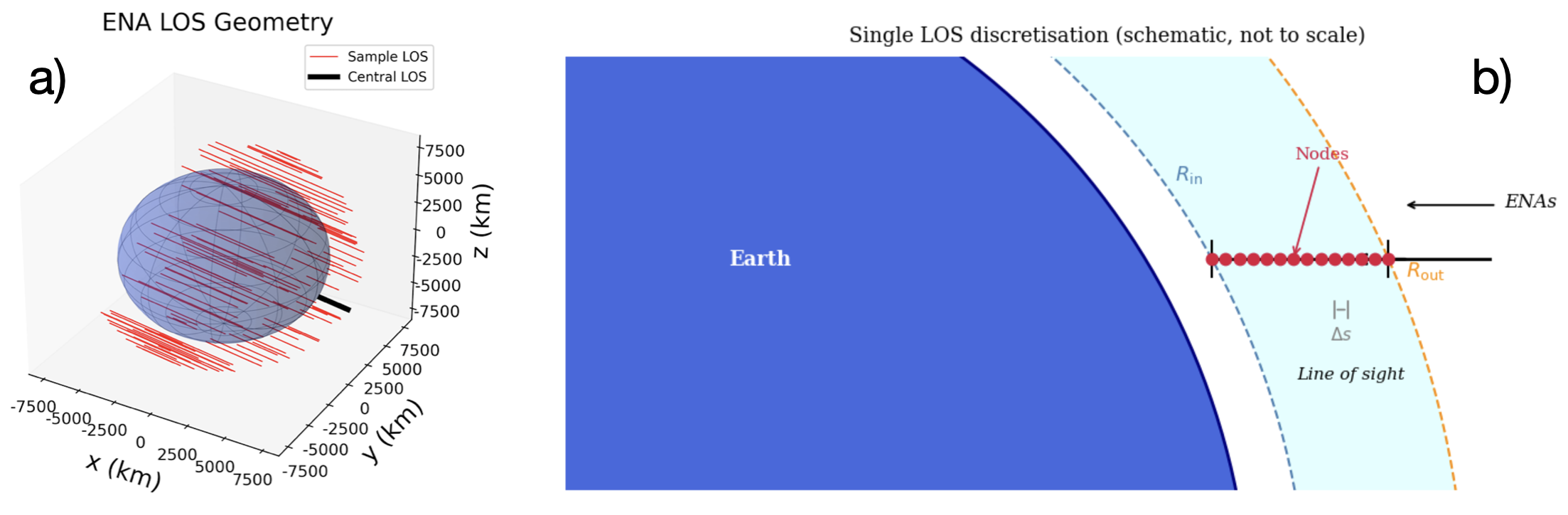}
    \caption{LOS geometry and discretization. Left panel (a): Three-dimensional illustration of the LOS geometry. Earth is shown as a blue sphere, a sample of the LOS is depicted in red, and the central LOS (Sun-Earth connection vector) is shown in black. Right panel (b): Close-up schematic of a single LOS discretized into nodes (red dots) with a spacing of $\Delta s = 5$\,km, propagating from $R_\mathrm{out}$ to $R_\mathrm{in}$ (not to scale).}
    \label{fig:los_geometry}
\end{figure}

To determine the ENA arrival direction, we compute the Sun-Earth connection vector at the snapshot time (2006 December 5, 1100UT). We model the incoming ENA flux as a beam of circular cross section with radius $R_\mathrm{out}$, represented by $N_\mathrm{LOS}$ straight LOS parallel to the connection vector. Starting points are distributed uniformly over the Sun-facing hemisphere at $R_\mathrm{out}$, and each LOS is discretized into nodes with a constant spacing between $R_\mathrm{out}$ and $R_\mathrm{in}$. The global geometry is illustrated in the left panel of Fig.~\ref{fig:los_geometry}, while the right panel shows a close-up of a single LOS, highlighting the LOS discretization into nodes. Since the ionosphere is treated in the corotating frame, each LOS is rotated at the particle arrival time by shifting its longitude by $-\Omega_\mathrm{Earth} \times t_\mathrm{arr}$.

We compute the total number of ENAs arriving at Earth over the considered emission time interval from the cross-sectional area of the beam, 
\begin{align}
    A_\mathrm{tot} = \pi \, R^2_\mathrm{out} \approx 2.2 \times 10^{18} \mathrm{cm}^2\,. \label{eq:area}
\end{align}
The number of ENAs in the $i$-th time bin and $k$-th energy bin is $N_{i,k} = \Phi_{i,k} \,A_\mathrm{tot}$, yielding the total $N_\mathrm{tot} = \displaystyle \sum_i \sum_k N_{i,k} \approx 1.3 \times 10^{20}$.

Because this number is large, we downsample using an MC approach, distributing $N_\mathrm{MC} = 10^4$ MC particles per LOS. The physical number of ENAs assigned to each LOS is
\begin{align}
    N_{i,k}^\mathrm{phys,LOS} = \frac{N_{i,k}^\mathrm{phys}}{N_\mathrm{LOS}}\,.
\end{align}
For each LOS, MC particles are allocated across the time-energy bins proportionally to $N_{i,k}^\mathrm{phys,LOS}$, with at least one MC particle assigned to each populated bin. The remaining MC particles are distributed using the largest-remainder method such that the total number of MC particles per LOS satisfies $\sum_{i,k}N_{i,k}^{\mathrm{MC}}=N_\mathrm{MC}$. Each MC particle carries a statistical weight
\begin{align}
    w_{i,k}^{\mathrm{MC}}=
    \begin{cases}
    \dfrac{N_{i,k}^{\mathrm{phys,LOS}}}{N_{i,k}^{\mathrm{MC}}}, & N_{i,k}^{\mathrm{MC}}>0,\\
    0, & \text{otherwise.}
    \end{cases}
\end{align}

The ionization processes considered are impact ionization from electrons, protons, He$^+$, O$^+$, O, N, O$_2$, N$_2$, and He, as well as charge exchange with O$^+$. Photoionization is neglected because ENAs traverse the simulation domain within a few seconds, while the characteristic photoionization timescale is several months. Using the photoionization rate from \citet{Olsen-etal-1994}, $\nu_\mathrm{photo} = \nu_0 (R_\odot / r)^2$, where $\nu_0 = 4 \times 10^{-3}$~s$^{-1}$ is the ionization rate at the solar surface and $r$ is the radial heliocentric distance, yields a rate of $\sim$$10^{-7}$~s$^{-1}$ at 1~au. The total ionization rate at each node is $\nu_\mathrm{tot} = \sum_j 
\sigma_j\,v_\mathrm{ENA}\,n_j$, and the survival probability along the LOS follows an exponential loss law, as given in Section~\ref{subsec:ionization_ENAs}. The cross sections of the ionization processes are discussed in Appendix~\ref{app:cross-sections}.

In practice, ionization events are located along the LOS using a cumulative optical depth approach. We accumulate 
\begin{align}
    \tau(s_k) = \sum_{j \leq k} \frac{\nu_\mathrm{tot,j}\,
    \Delta s_j}{v_\mathrm{ENA}}\,,
\end{align}
where $\tau(s_k)$ is the accumulated optical depth along the path up to node $k$. We then draw a random number $U \sim \mathcal{U}(0,1)$, and compute the optical depth threshold $\tau^* = - \ln U$ for each LOS. Ionization is triggered at the first node where $\tau(s_k) \geq \tau^*$, which is equivalent to sampling according to $P_\mathrm{ion} = 1 - \exp[-\tau(s_k)]$. The ionization time, node coordinates, momentum, pitch angle, and statistical weight are then stored as injection samples for PARADISE.

\begin{figure*}[t]
    \centering
    \includegraphics[width=0.6\textwidth]{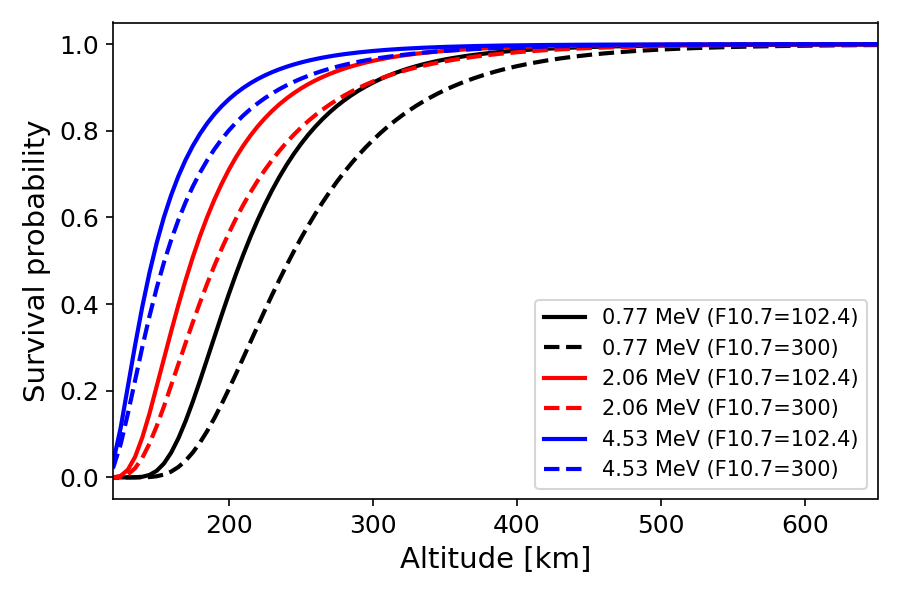}
    \caption{ENA survival probability as a function of altitude for three representative energy channels, calculated according to Eq.~\eqref{eq:P_surv}. Solid lines correspond to the solar activity conditions on 2006 December 5 (F10.7 $=$ 102.4) and dashed lines to an enhanced level of approximately three times this value (F10.7 $=$ 300), with all other parameters unchanged.}
    \label{fig:survival_probability}
\end{figure*}

Figure~\ref{fig:survival_probability} shows the survival probabilities as functions of altitude, calculated according to Eq.~\eqref{eq:P_surv} along the central LOS for three representative energy channels. The survival probabilities remain approximately unity down to about 500~km altitude, while the sharp drop develops below it as the atmosphere becomes denser. Lower-energy ENAs are ionized at higher altitudes due to their larger cross sections. For enhanced solar activity (F10.7 $=$ 300, dashed lines), the survival probability curves shift to higher altitudes across all energy channels. This reflects the thermospheric expansion driven by the increased solar EUV heating and is in agreement with Fig.~\ref{fig:f107_O_density}, where the effect of enhanced solar activity on the density of atomic oxygen is shown.

\section{Cross sections}\label{app:cross-sections}
\begin{figure*}[t]
    \centering
    \includegraphics[width=\textwidth]{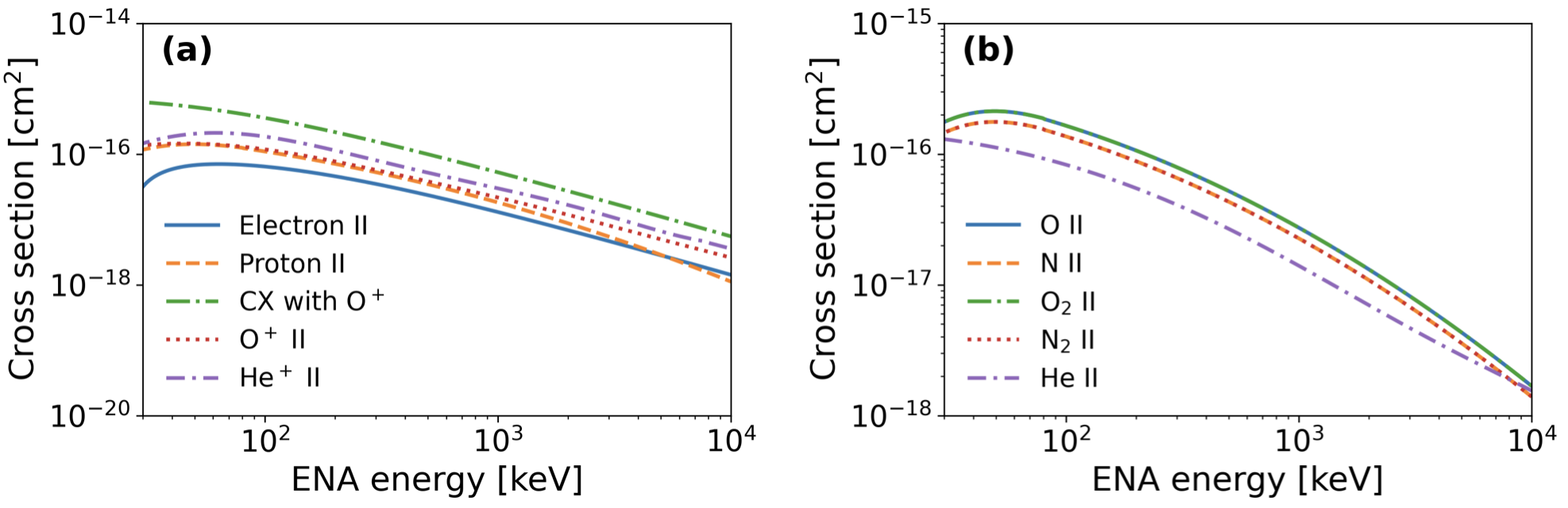}
    \caption{Cross sections of the interaction processes included in the ENA model. Panel (a) shows the ion interactions considered in the model, including electron and proton impact ionization, charge exchange with O$^+$, and impact ionization by O$^+$ and He$^+$. Panel (b) shows impact ionization by neutral target species. Cross sections for O, N, O$_2$, and N$_2$ are approximated using the empirical $Z$-scaling described in the main text.}
    \label{fig:cross_sections}
\end{figure*}

The cross sections of the various ionization processes are displayed in Fig.~\ref{fig:cross_sections}. Panel (a) contains the cross sections for impact ionization (II) from electrons, protons, O$^+$, and He$^+$, as well as charge exchange (CX) with O$^+$. The electron II cross section is computed using the binary-encounter-dipole (BED) model of \citet{Kim-Rudd-1994}. The total ionization cross section is
\begin{align}
    \sigma_\mathrm{II}^\mathrm{e} = S \left[F_1 \ln t + F_2 \left(1 - \frac{1}{t}\right) + \frac{1}{2} F_3 \left(1 - \frac{1}{t^2} \right) \right]\,, \label{eq:II_electrons_cs}
\end{align}
where $t = T/B$, $u = U/B$, and $S = 4\, \pi \, a_0^2\, N (\mathrm{Ry}/B)^2$. Here, $T$ is the kinetic energy of the incident electron (the electron in the ENA rest frame), $B$ is the ionization (binding) energy of the target electron, $U$ is the average kinetic energy of the bound electron (here, $U = B = 13.6$~eV for H), N is the occupation number of the subshell ($N = 1$ for H 1s), $a_0$ is the Bohr radius, and $\mathrm{Ry} = 13.6$~eV is the Rydberg energy. The coefficients are $F_1 = -F_2/(t+1)$, $F_2 = 1/(t + u + 1)$, and $F_3 = 4\,u\,F_2 / 3$.

Proton impact ionization is calculated using the tabulated cross sections compiled by \citet{Barnett-etal-1990}. At energies below 80~keV, we evaluate the Chebyshev polynomial parametrization provided in the compilation. Since the Chebyshev expansion diverges outside its fitted energy range, we follow the approach of \citet{Randol-etal-2023} and replace it above 80~keV by a lognormal function derived therein,
\begin{align}
    \sigma_\mathrm{II}^\mathrm{p} = \frac{a_1}{E} \exp \Bigg\lbrace-\frac{\left[\log_{10}(E/\mathrm{keV}) - a_2 \right]^2}{a_3^2} \Bigg\rbrace\,, \label{eq:II_p_cs}
\end{align}
where $E$ is the ENA energy in keV and $a_1$, $a_2$, and $a_3$ are fit parameters obtained from cross section data in \citet{Barnett-etal-1990}. We use $a_1 = 1.82 \times 10^{-14}$~cm$^2$, $a_2 = 3.01$, and $a_3 = 1.419$. 

Charge exchange between ENAs and O$^+$ ions is computed using the empirical parameterization presented in \citet{Lindsay-Stebbings-2005},
\begin{align}
    \sigma_\mathrm{CX}^{\mathrm{O}^+} = \sigma_0 \, \left[a_1 - a_2 \ln (E/\mathrm{keV})\right]^2 \left[1 - \exp(-a_3 / E)\right]^{0.8}\,,\label{eq:cx_Op_cs}
\end{align}
where $E$ is the collision energy in keV, $\sigma_0 = 10^{-16}$~cm$^2$, and the fit parameters are $a_1 = 3.13$, $a_2 = 0.17$, and $a_3 = 87.5$~keV. 

Impact ionization of ENAs by O$^+$ ions is based on the tabulated cross sections compiled by \citet{Phaneuf1987}. To obtain a continuous representation, we fitted the tabulated values in $\log_{10} \sigma$-$\log_{10} E$ space using an eighth-order Chebyshev polynomial. Similarly, impact ionization by He$^+$ ions is calculated from the tabulated cross sections of \citet{Barnett-etal-1990}, using the same interpolation procedure as for $O^+$.

Panel (b) of Fig.~\ref{fig:cross_sections} shows the cross sections by the neutral targets O, N, O$_2$, N$_2$, and He. For O, N, O$_2$, and N$_2$, we approximate the cross-sections by scaling the proton II cross section according to the empirical atomic-number dependence reported by \citet{Hojvat-etal-1979},
\begin{align}
\sigma_{\mathrm{II}}^{Z}(E) = \sigma_{\mathrm{H}^{+}}(E)\,
\frac{-0.120 + 0.101Z + 4.32\times 10^{-3}Z^{2}}{-0.120 + 0.101 \times 6 + 4.32\times10^{-3} \times 6^{2}}\,, \label{eq:scaling_law_II_neutrals}
\end{align}
where $Z$ is the atomic number of the neutral target. The scaling is normalized to carbon $Z=6$, following the original parameterization of \citet{Hojvat-etal-1979}. For He, the impact ionization cross section is taken directly from the tabulated data of \citet{Barnett-etal-1990} using the same interpolation procedure as for O$^+$.

Charge exchange with neutral H and He$^+$ were examined but omitted from the model, as their cross sections are several orders of magnitude smaller than those of the dominant ionization and charge exchange processes over the considered energy range.

\begin{figure*}[t]
    \centering
    \includegraphics[width=0.7\textwidth]{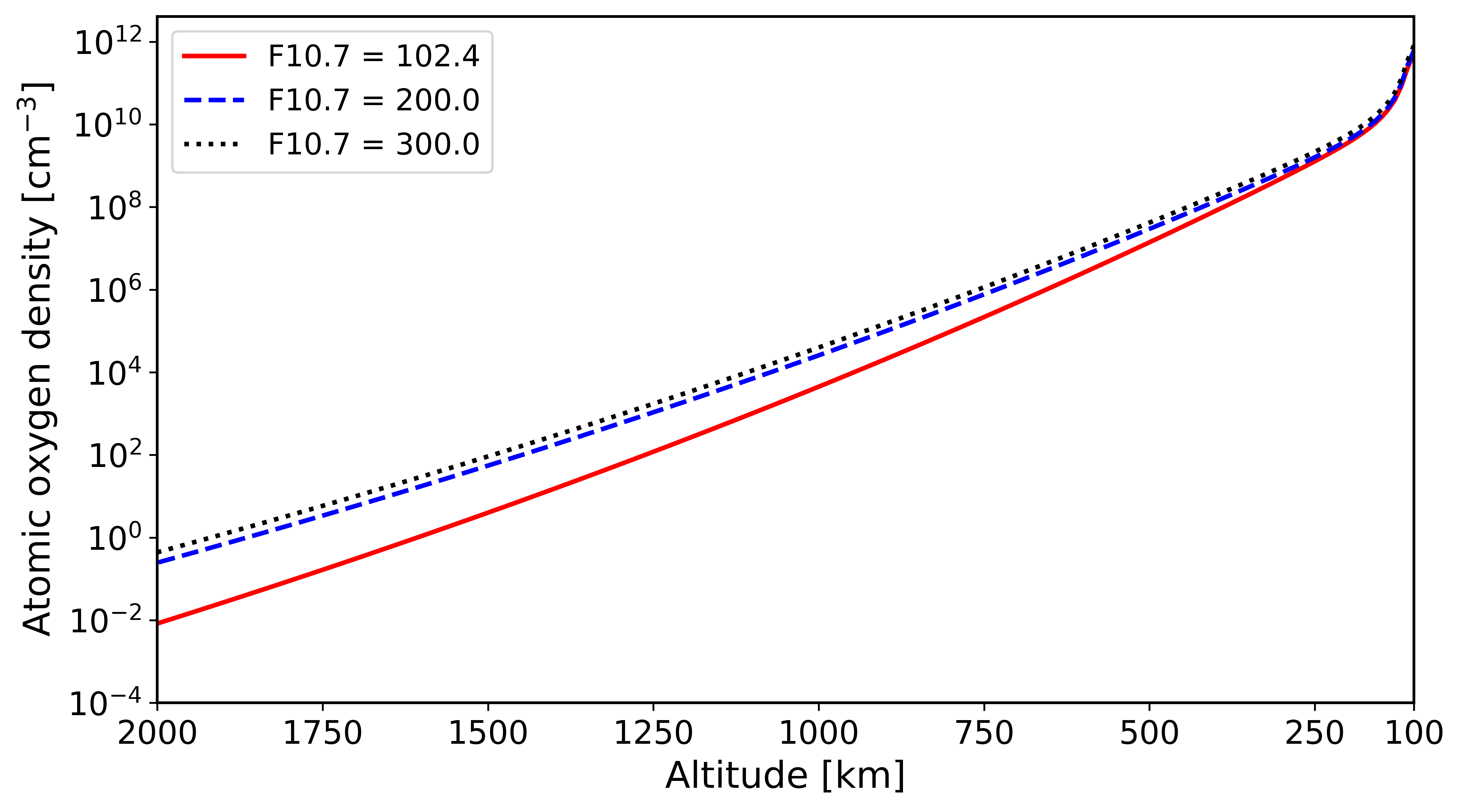}
    \caption{Atomic oxygen density as a function of altitude at about $-22^\circ$ latitude and about $13^\circ$ longitude. The adopted average value of F10.7 $=$ 102.4 is compared with enhanced levels of approximately two and three times this value.}
    \label{fig:f107_O_density}
\end{figure*}

The atmospheric densities used in the ENA model are based on averaged solar and geomagnetic conditions. However, the instantaneous F10.7 flux can be significantly higher, particularly during strong solar activity. The 2006 December 5 event considered here occurred during solar minimum, while the associated X9-class flare could produce substantially enhanced solar flux. Figure~\ref{fig:f107_O_density} illustrates this sensitivity using atomic oxygen densities (as a representative species) at the dayside location along the Sun-Earth connection line from the NRLMSISE-00 model for F10.7 values of 102.4 (adopted value), 200, and 300. Near the outer boundary of the simulation domain, the resulting densities differ by nearly two orders of magnitude, while the differences become progressively smaller toward lower altitudes. The effect of these density differences on the ENA survival probability is illustrated in Fig.~\ref{fig:survival_probability}.

\section{Model comparison}\label{app:comparison}

\begin{figure*}[ht]
    \centering
    \begin{minipage}{0.49\linewidth}
        \centering
        \includegraphics[width=\linewidth]{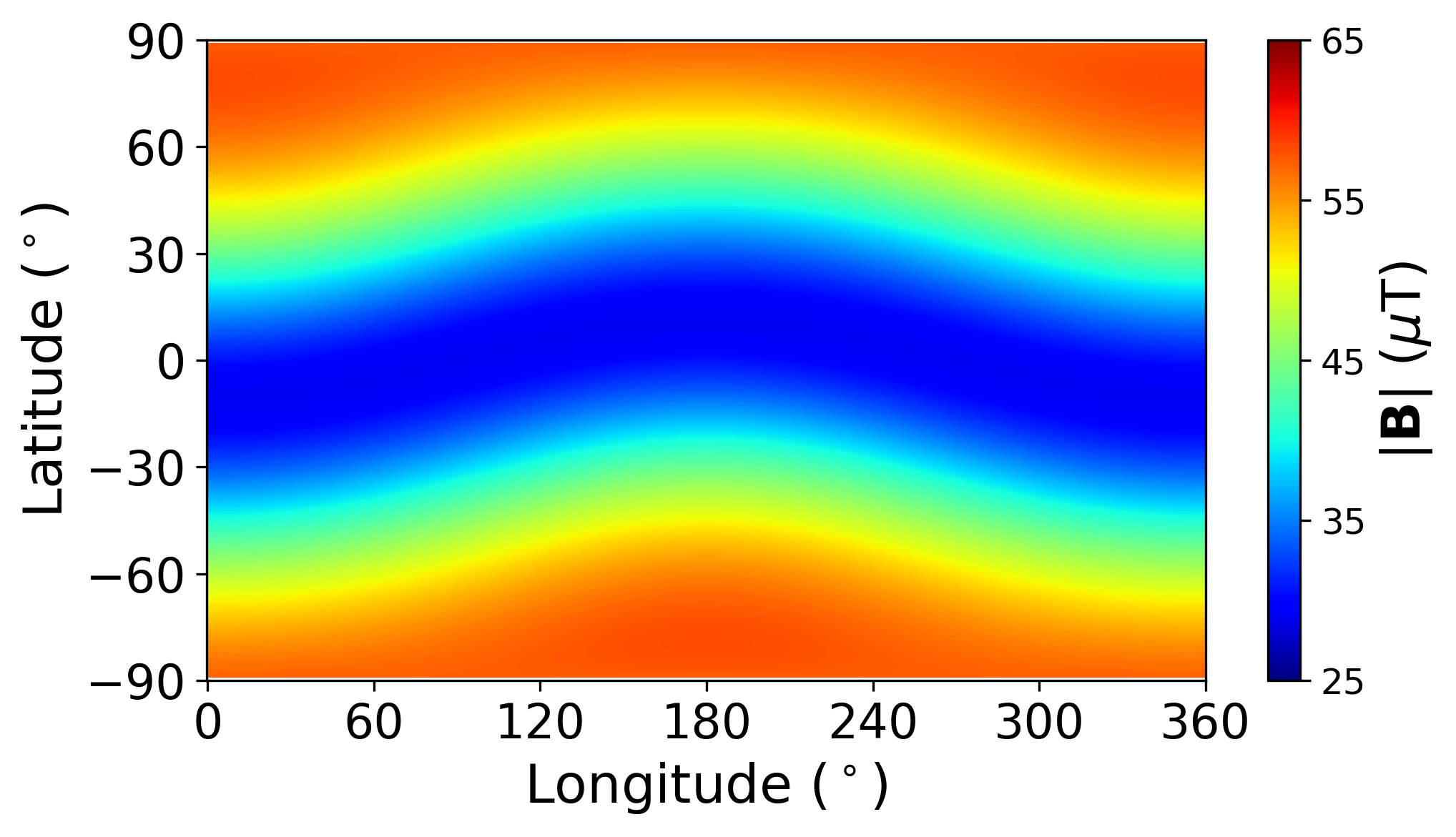}
    \end{minipage}
    \hfill
    \begin{minipage}{0.49\linewidth}
        \centering
        \includegraphics[width=\linewidth]{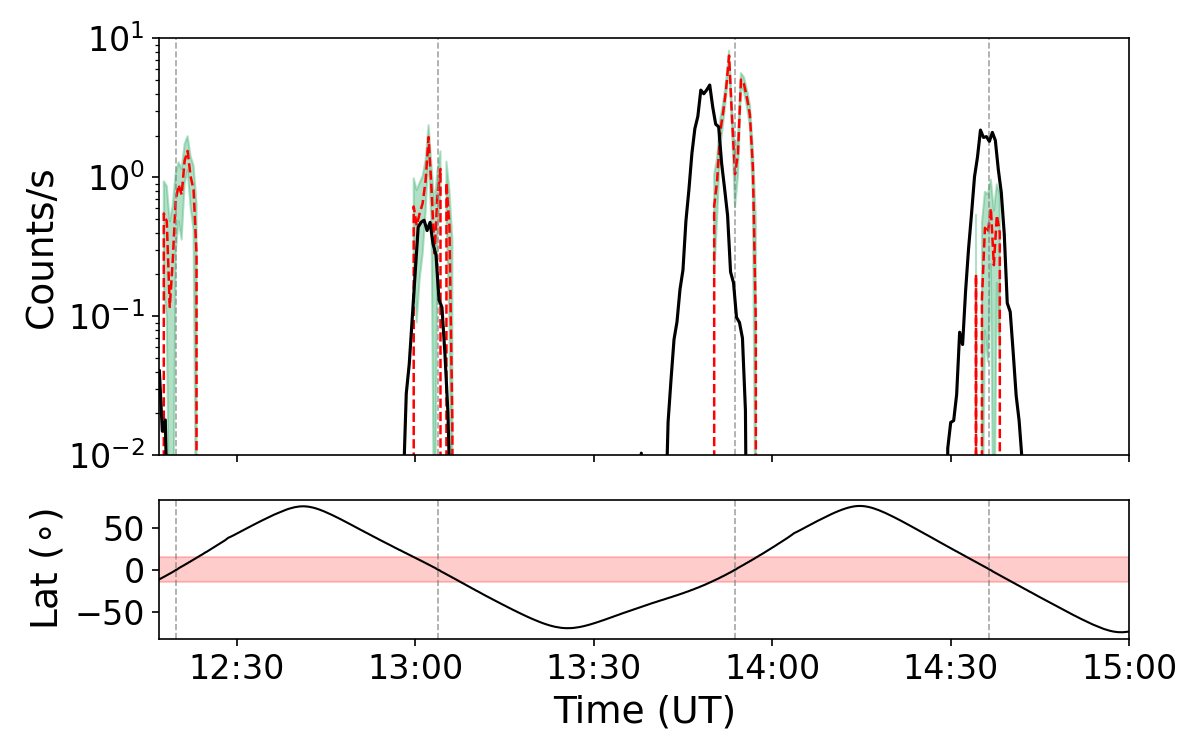}
    \end{minipage}
    \caption{Dipole field and count rates. The left panel shows the magnetic field strength at 150~km altitude for the tilted dipole configuration. The right panel displays the PARADISE count rates for the dipole field as solid black curves, together with the background-subtracted SAMPEX count rates as red dashed lines and their 1$\sigma$ uncertainty bands as light-green shaded regions. The vertical gray dashed lines mark the equatorial crossings with the MLT given in the caption of Fig.~\ref{fig:sampex}.}
    \label{fig:dipole}
\end{figure*}

To assess the sensitivity to the magnetic field model, we repeated the simulation using an idealized tilted dipole with tilt angle $\delta = 11^\circ$ and equatorial surface field $B_0 = 30$~$\mu$T \citep{Stroth-2018}. The dipole field map at 150~km altitude is shown in the left panel of Fig.~\ref{fig:dipole}, and the resulting count rates in the right panel by using the maximum directional intensity. The dipole reproduces the overall qualitative structure with some differences. The largest peak, between 1345UT and 1400UT, shows slightly larger count rates than in the IGRF simulation, consistent with stronger trapping in the idealized symmetric field. However, the total count over the entire simulation window is $\sim$970, approximately 52\% of the SAMPEX counts, and the earlier peak during the first equatorial pass is much less pronounced in the dipole case compared to the IGRF simulation and SAMPEX observations. Furthermore, the third equatorial pass shows a notable shift to lower magnetic latitudes in the dipole case, where significant count rates appear at latitudes outside the $\pm 15^\circ$ window. Examining the total counts during individual passes, the dipole strongly overestimates the fourth pass by nearly a factor of 6. The first three passes are underestimated, with the first pass capturing only $\sim$0.4\% of the observed counts. This suggests that departures from an ideal dipole field noticeably affect the distribution of trapped particles across individual passes, even if the overall temporal structure is qualitatively reproduced.

\newpage

% References
\bibliography{enas}{}
\bibliographystyle{aasjournal}

\end{document}